\documentclass[journal]{IEEEtran}

\usepackage{amsmath,amssymb,amsthm}
\usepackage{graphicx}
\usepackage{booktabs}
\usepackage{tabularx}
\usepackage{array}
\usepackage{algorithm}
\usepackage{algpseudocode}
\usepackage{cite}
\usepackage[hidelinks]{hyperref}

\title{OAPC: Structured Multi-Agent Coordination for Scalable Cooperative Edge Caching}

\author{Chao Liang, Ning Yang, Senior Member, IEEE,
Yibo Liu, Miaoxin Shen, and Haojin Li%
\thanks{Corresponding author: Ning Yang.}%
\thanks{Chao Liang is with Wuhan University, Wuhan, China
(e-mail: chaoliang@whu.edu.cn).}%
\thanks{Ning Yang is with the Institute of Automation,
Chinese Academy of Sciences, Beijing 100190, China
(e-mail: ning.yang@ia.ac.cn).}%
\thanks{Yibo Liu is with The Chinese University of Hong Kong,
Shenzhen, China
(e-mail: yiboliu@link.cuhk.edu.cn).}%
\thanks{Miaoxin Shen is with the University of the Chinese Academy
of Sciences, Beijing, China
(e-mail: shenmiaoxin25@mails.ucas.ac.cn).}
\thanks{Haojin Li is with the University of Science and Technology Beijing, China (e-mail: Haojin.li@sony.com).}%
}

\begin{document}
\bstctlcite{BSTcontrol}

\maketitle

\begin{abstract}
Cooperative edge cache replacement is difficult to scale because growing content catalogs expand local replacement choices, while overlapping coverage couples the decisions of multiple base stations. Modeling each cache-enabled base station as a decision-making agent, this paper presents Overlap-Aware Parallel Caching (OAPC), a structured policy for scalable multi-agent cache replacement. A shared agent--file encoder combines cache availability with demand observations over multiple time windows to inform future-oriented decisions. File-wise attention aggregates information across overlapping agents to account for complementary and redundant content. A parallel conditional pointer decoder generates feasible replacement actions without enumerating joint choices, supporting low-latency inference. Experiments on eight benchmark scenarios show that OAPC achieves the highest or near-highest cooperative cache hit rate across all tested settings. At large scale, it improves the hit rate over the strongest baseline in each scenario by 3.45--4.24 percentage points and achieves lower inference latency than these baselines. Joint decisions remain within single-digit milliseconds across the large-scale benchmarks. In addition, extensive zero-shot experiments demonstrate that the frozen OAPC policy maintains competitive performance across a broad range of unseen network and demand configurations, without requiring any retraining.
\end{abstract}


\section{Introduction}

The evolution of 5G and emerging 6G wireless networks is increasing the demand for data-intensive services with low latency and reliable access \cite{saad2020sixg,shi2016edge,mao2017mec}. Edge caching supports these services by placing frequently requested files close to users, thereby reducing backhaul traffic and service delay \cite{6600983,bastug2014proactive}. In dense deployments, several cache-enabled agents may serve the same users. Storing a file at one agent can extend its availability or duplicate content already accessible through another agent. Cache replacement therefore becomes a cooperative multi-agent optimization problem in which local storage decisions jointly determine network-wide service performance.

An effective replacement policy must anticipate future demand from observed requests. Recent requests reveal changing preferences, but the value of storing a file depends on its usefulness over subsequent requests \cite{traverso2013temporal,wu2019dynamic}. Overlapping coverage introduces a further dependency: that value also depends on the content available at neighboring agents. Improving a local cache in isolation may consequently offer little network-wide benefit. The policy must coordinate these interdependent choices while adapting to evolving demand.

Existing approaches expose a persistent trade-off between replacement quality and decision efficiency. Classical replacement rules are inexpensive, but they rely primarily on local request statistics and do not explicitly coordinate overlapping caches \cite{10.1145/954339.954341}. Online optimization captures capacity and service constraints, although its iterative computation and fractional outputs complicate real-time discrete replacement \cite{mhaisen_online_2022}. Multi-agent reinforcement learning can model cooperative decisions, but catalog-specific action heads and agent-specific networks become expensive as the system grows \cite{dassanayake_multi-agent_2024,joint_caching,yang2025beyondedge}. Text-based language-model controllers introduce additional latency through prompt processing and autoregressive generation \cite{yang_cooperative_2026}. A scalable replacement policy must therefore combine demand adaptation, overlap-aware coordination, feasible action generation, and low decision latency.

To meet these requirements, this work introduces Overlap-Aware Parallel Caching (OAPC). A shared agent-file encoder summarizes cache availability and observed demand over multiple time windows, providing evidence for assessing the future utility of candidate files. File-wise attention aggregates representations among agents with overlapping coverage, allowing replacement decisions to account for complementary and redundant content. A conditional pointer decoder then generates each agent's insertion-or-NoOp action with conditioned eviction in parallel, producing feasible replacements without joint-action enumeration and enabling low-latency joint decisions. Shared parameters and a candidate-based interface also allow the trained policy to operate across different network and demand configurations without retraining.

The main contributions are summarized as follows.
\begin{enumerate}
    \item \textbf{Cooperative caching formulation.}
    Cooperative edge cache replacement is formulated as a sequential multi-agent optimization problem. Each cache-enabled agent makes constrained local decisions, while overlapping service regions couple their contributions to the network-wide cooperative hit rate.

    \item \textbf{Overlap-aware representation.}
    A shared agent-file encoder combines cache availability with observed demand to inform future-oriented replacement decisions. File-wise attention aggregates these representations across overlapping agents, enabling the policy to account for both anticipated demand and complementary content availability.

    \item \textbf{Feasible parallel decision-making.}
    A shared conditional pointer decoder selects a legal insertion or NoOp for each agent and conditions eviction on the selected insertion. Parallel action generation avoids catalog-specific output heads and joint-action enumeration, reducing the computation required for low-latency replacement decisions.

    \item \textbf{Scalability and transfer validation.}
    OAPC is evaluated against classical rules, online optimization, multi-agent reinforcement learning, and language-model controllers across network scales. The results demonstrate strong cooperative hit rates with low joint-decision latency. A frozen policy also generalizes to unseen network and demand configurations without retraining.
\end{enumerate}
\section{Related Work}

\subsection{Caching Policies and Online Optimization}

Edge caching reduces backhaul traffic by storing content close to users, with its effectiveness depending on how storage is coordinated across the network. FemtoCaching optimizes content placement at distributed helpers \cite{6600983}, and coded caching jointly designs placement and delivery to reduce transmission load \cite{maddahali2014fundamental}. User-centric clustering and cooperative coded caching incorporate service topology into placement decisions \cite{zhang2018usercentric,wu_multi-agent_2021}. Joint caching--transmission methods further account for the interaction between stored content and wireless delivery \cite{joint_caching}. Beyond placement, online replenishment under time-varying popularity addresses the need to update caches as demand evolves \cite{f8bb37777db64680b73f21eb02ecffe2}.

Classical replacement policies offer low-cost updates based on observed requests. Least recently used (LRU), first-in first-out (FIFO), and least frequently used (LFU) rely on recency, insertion order, and access frequency, respectively \cite{10.1145/954339.954341}. Studies of temporal locality further establish the importance of recent demand observations \cite{traverso2013temporal}. Paschos et al. develop regret-minimizing caching without assuming a known request model \cite{paschos2019noregret}. Optimistic follow-the-regularized-leader incorporates request predictions into online updates \cite{mhaisen_online_2022}. Adapting fractional-placement policies to the setting considered here requires an additional mapping to feasible one-swap replacements. The present work instead learns discrete replacement decisions that account for demand evolution and content availability across overlapping caches.

\subsection{Reinforcement Learning and Coordination}

Reinforcement learning enables caching policies to adapt through interaction with changing demand. Existing methods use function approximation to learn from local and global popularity \cite{sadeghi2018scalable}, Wolpertinger architectures to handle large action spaces \cite{zhong2020drlcache}, and adaptive or recurrent policies to capture demand dynamics \cite{wang2024adaptive,wu2019dynamic}. Cooperative controllers extend these approaches to multiple caches with shared service objectives \cite{dassanayake_multi-agent_2024,joint_caching,wu_multi-agent_2021}. Scalability has also been studied through parameter sharing \cite{9898089}, communication-efficient federated training \cite{zhang2024federated}, and meta-reinforcement learning for adaptation across environments \cite{wei2024metacache}. These approaches address model size, training overhead, and adaptability. Cooperative replacement additionally requires a representation that connects demand for each file to its availability at neighboring caches.

Multi-agent learning methods differ in how they incorporate information from other agents. Centralized critics and value factorization exploit joint information during training \cite{lowe_multi-agent_2020,rashid2018qmix}. Multi-agent extensions of proximal policy optimization (PPO) also support cooperative policy learning \cite{schulman_proximal_2017,yu2022mappo}, and attention-based critics identify relevant agent information for value estimation \cite{iqbal2019attentioncritic}. Policy-level communication provides another means of coordination. CommNet and differentiable communication learn message exchange between agents \cite{sukhbaatar2016commnet,foerster2016communication}, with Attentional Communication and TarMAC introducing selective and targeted interactions \cite{jiang2018learningattentionalcommunicationmultiagent,das2020tarmactargetedmultiagentcommunication}. OAPC builds on policy-level communication by aligning messages for the same file across agents with overlapping coverage. This alignment relates neighboring cache availability directly to local replacement decisions.

\subsection{Neural Combinatorial Optimization}

Neural combinatorial optimization constructs discrete solutions through learned selection rules. Pointer Networks select elements directly from variable-size inputs \cite{vinyals_pointer_nodate}. Reinforcement learning allows such models to be trained without optimal solution labels \cite{bello2017nco}, and attention-based routing models further develop the encoder--decoder architecture \cite{kool2019attention}. POMO improves training through multiple solution trajectories and a shared baseline \cite{kwon2020pomo}. PARCO extends pointer-based construction to multi-agent problems by combining inter-agent communication with parallel decoding \cite{c93d7d7836ae4895a22924534fce6fc9}. Together, these studies provide mechanisms for learning decision policies and selecting actions without a fixed output dictionary.

Set-based architectures support the corresponding input representations. Deep Sets characterizes permutation-invariant functions \cite{zaheer2017deepsets}, and Set Transformer captures interactions within sets through attention and pooling \cite{lee2019settransformer}. Such representations permit shared processing across inputs of different sizes. Cooperative cache replacement nevertheless requires the representation and decoder to reflect storage-specific dependencies. The value of caching a file depends on its availability through other covering agents, and insertion must be paired with a feasible eviction. OAPC incorporates these dependencies through file-aligned communication and parallel conditional decoding over the current insertion and eviction sets.

\subsection{Language-Model Controllers}

Large language models (LLMs) have been explored as decision-making models for wireless systems \cite{yang2026decisionsurvey}. For mobile edge computing, Yang et al. combine multi-turn reasoning with look-ahead collaborative simulation to account for the long-term effects of task offloading. Their controller also transfers across network topologies without retraining \cite{yang2026multiturn}. In cooperative caching, cache states and requests are serialized into prompts, and supervised fine-tuning learns replacement decisions from expert demonstrations \cite{yang_cooperative_2026}. The controller is subsequently refined using group-relative policy optimization (GRPO), introduced in DeepSeekMath \cite{shao2024deepseekmath}. Related work applies LLM-based decision-making to large-scale spectrum access \cite{yang2026llmdrivenlargescalespectrumaccess}. These studies demonstrate the potential of language models to support adaptation and structured decisions across wireless tasks.

The computational requirements of these controllers depend on their decision interface. Text-based policies require prompt processing, autoregressive generation, and action parsing, making context capacity and inference latency relevant as system size increases. These costs are not inherent to every LLM-based controller. NetLLM uses domain-specific output heads to generate networking decisions without autoregressive text generation \cite{wu2024netllm}. OAPC instead adopts a compact numerical policy tailored to cooperative replacement. Shared agent--file representations encode observed demand and cache availability, overlap-aware communication captures interactions between caches, and conditional pointers generate feasible actions in parallel. This design integrates demand adaptation and multi-agent coordination within a policy intended for low-latency control.
\section{System Model and Problem Formulation}\label{sec3}

We study cooperative cache replacement as a multi-agent sequential decision problem. Each agent controls its own cache, while overlapping user coverage couples their service benefits. The objective is to learn a causal joint policy that coordinates local replacements to maximize the average cooperative cache hit rate.

\subsection{Cooperative System and Interaction Structure}

The system consists of an origin server, \(B\) agents with storage and replacement capabilities, and \(U\) users. Let \(\mathcal B\triangleq\{1,\ldots,B\}\) and \(\mathcal U\triangleq\{1,\ldots,U\}\) denote the agent and user index sets, respectively. The origin server stores a catalog \(\mathcal F\triangleq\{1,\ldots,F\}\) of files. Agent \(b\) maintains a cache of capacity \(C_b\) files, where \(1\leq C_b\leq F\). 

User coverage remains fixed over the decision horizon and is specified by \(\mathbf A\in\{0,1\}^{U\times B}\), where \(A_{ub}=1\) indicates that agent \(b\) covers user \(u\). Every user is covered by at least one agent. We define the covering agents of user \(u\) as \(\mathcal B_u\triangleq\{b\in\mathcal B:A_{ub}=1\}\), and the users covered by agent \(b\) as \(\mathcal U_b\triangleq\{u\in\mathcal U:A_{ub}=1\}\). An user request can be served from a cache if at least one covering agent stores the requested file. Otherwise, the file is fetched from the origin server through the backhaul.

The overlap relation among agents is represented by an undirected graph \(\mathcal G\triangleq(\mathcal B,\mathcal E)\), with
\begin{equation}
  \{b,b'\}\in\mathcal E
\quad\Longleftrightarrow\quad
b\neq b'\ \text{ and }\ \mathcal U_b\cap\mathcal U_{b'}\neq\varnothing.
\label{eq:1}  
\end{equation}
An edge identifies two agents whose cache contents can affect service to a common user. The graph therefore encodes direct overlap-induced interactions among agents. The underlying service relation is still specified by \(\mathbf A\): when a user is covered by more than two agents, its cache hit depends jointly on all of them.\autoref{fig:problem}(a) illustrates the coverage relation and current-slot service, where a request is a cache hit if any covering agent stores the requested file.

\subsection{Causal Replacement Dynamics}
Time is divided into slots. At the beginning of slot \(t\), before the current requests arrive, agent \(b\) holds cache \(S_{b,t}\subseteq\mathcal F\), with \(|S_{b,t}|=C_b\). The joint cache state is \(\mathbf S_t\triangleq(S_{1,t},\ldots,S_{B,t})\), inherited from the preceding slot's replacement decisions or specified by the initial state when \(t=0\). Each user \(u\) then requests file \(q_{u,t}\in\mathcal F\), yielding \(\mathbf Q_t\triangleq(q_{1,t},\ldots,q_{U,t})\). Cache hits for these requests are determined using the existing state \(\mathbf S_t\).

After observing \(\mathbf Q_t\), agents select the joint replacement action \(\mathbf a_t\), allowing at most one replacement per agent as in the current-request-constrained setting of\cite{yang_cooperative_2026}. Applying \(\mathbf a_t\) to \(\mathbf S_t\) produces \(\mathbf S_{t+1}\), which is used to serve the next requests \(\mathbf Q_{t+1}\). Replacement decisions must therefore use observed demand to anticipate subsequent file requests and account for how the retained content affects service later.

The files requested by users covered by agent \(b\) form the set \(\mathcal R_{b,t}\triangleq\{q_{u,t}:u\in\mathcal U_b\}\). An inserted file must be requested locally in the current slot and absent from the local cache. The complete insertion-candidate set is therefore \(\mathcal C_{b,t}\triangleq\mathcal R_{b,t}\setminus S_{b,t}\). Eligibility is determined locally: a requested file may be inserted even if another covering agent already caches it.

\begin{figure}[!ht]
    \centering
    \includegraphics[width=\columnwidth]{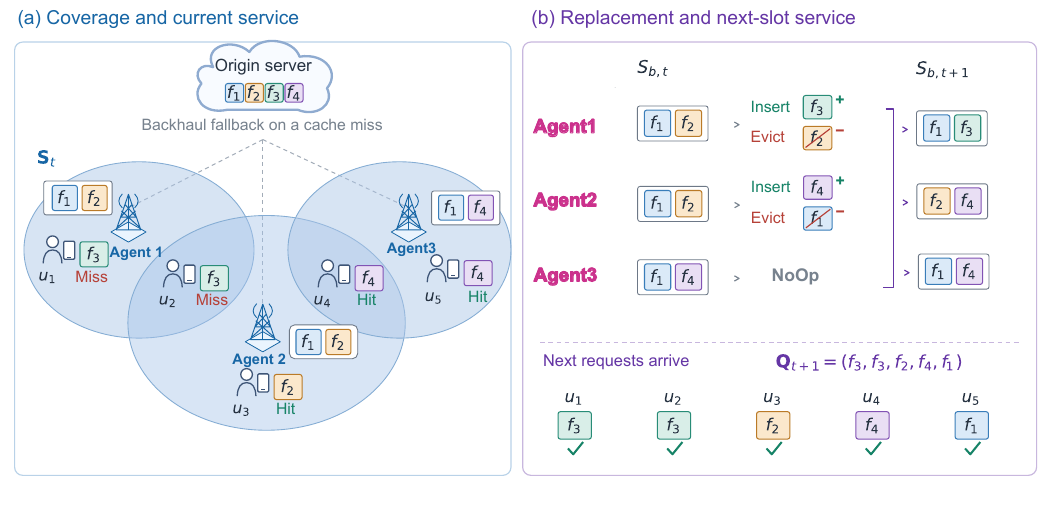}
    \caption{Illustration of cooperative cache replacement. (a) Requests at slot $t$ are served by the current caches of covering agents, whose overlapping coverage enables shared access to cached files. (b) Each agent replaces at most one file or selects NoOp, and the updated caches serve requests at slot $t + 1$.}
    \label{fig:problem}
\end{figure}

Agent \(b\) either retains its current cache or replaces one cached file with one candidate. Its feasible action set is
\begin{equation}
\mathcal A_{b,t}
\triangleq
\{\mathrm{NoOp}\}
\cup
\bigl(\mathcal C_{b,t}\times S_{b,t}\bigr).
\label{eq:2}
\end{equation}
For \(a_{b,t}=(f^{\mathrm{in}}_{b,t},f^{\mathrm{out}}_{b,t})\), the local transition is
\begin{equation}
S_{b,t+1}=
\begin{cases}
S_{b,t}, & a_{b,t}=\mathrm{NoOp},\\[2pt]
\bigl(S_{b,t}\setminus\{f^{\mathrm{out}}_{b,t}\}\bigr)
\cup\{f^{\mathrm{in}}_{b,t}\},
& a_{b,t}=(f^{\mathrm{in}}_{b,t},f^{\mathrm{out}}_{b,t}).
\end{cases}
\label{eq:3}
\end{equation}
All local actions refer to the same pre-update state and are applied simultaneously. Because caches are separate and there is no shared replacement budget, feasibility factorizes across agents:
\begin{equation}
\mathbf a_t\triangleq(a_{1,t},\ldots,a_{B,t})
\in\mathcal A_t
\triangleq\prod_{b\in\mathcal B}\mathcal A_{b,t}.
\label{eq:4}
\end{equation}
Different agents may insert the same file without violating feasibility. Whether such replication is beneficial depends on the users they cover and the other files available to those users.\autoref{fig:problem}(b) illustrates the cache update: agents 1 and 2 each perform one replacement, while agent 3 chooses NoOp. The updated caches serve the requests arriving in the next slot.

\subsection{Joint Policy Optimization}
Let \(\mathcal T\triangleq\{0,\ldots,T-1\}\) be the decision horizon, with initial cache state \(\mathbf S_0=\mathbf S^{\mathrm{init}}\). Let \(\mathcal H_t\) denote the request history observed before slot \(t\). A deterministic centralized joint policy \(\pi\) maps the causal information \(\mathcal I_t\) to a feasible joint replacement action:
\begin{equation}
\mathcal I_t\triangleq
\bigl(\mathbf A,\mathbf S_t,\mathcal H_t,\mathbf Q_t\bigr),
\qquad
\mathbf a_t=\pi(\mathcal I_t)\in\mathcal A_t.
\label{eq:5}
\end{equation}
Therefore this information specification permits the policy to use summaries of past requests. The next request \(\mathbf Q_{t+1}\) is unavailable when \(\mathbf a_t\) is selected. Once it arrives, the cooperative hit indicator and reward are
\begin{equation}
h_{u,t+1}\triangleq
\mathbf 1\!\left\{
q_{u,t+1}\in\bigcup_{b\in\mathcal B_u}S_{b,t+1}
\right\},
\qquad
r_t\triangleq\frac1U\sum_{u\in\mathcal U}h_{u,t+1}.
\label{eq:6}
\end{equation}
Each user contributes at most one hit, regardless of how many covering agents store its requested file. The request process is exogenous to the replacement actions, and actions influence rewards through the cache states they produce.

Define the feasible joint cache-state space as \(\mathfrak S\triangleq\prod_{b\in\mathcal B}\{S_b\subseteq\mathcal F:|S_b|=C_b\}\), and let \(\boldsymbol\Gamma\) denote the simultaneous application of \eqref{eq:3}. The optimization problem over deterministic causal joint policies is
\begin{equation}
\begin{aligned}
\mathbf P:\quad
\max_{\pi}\quad
&J_T(\pi)\triangleq
\mathbb E_{\pi}\!\left[\frac1T\sum_{t\in\mathcal T}r_t\right]\\
\mathrm{s.t.}\quad
&\mathbf a_t=\pi(\mathcal I_t)\in\mathcal A_t,
&&t\in\mathcal T,\\
&\mathbf S_{t+1}=\boldsymbol\Gamma(\mathbf S_t,\mathbf a_t)\in\mathfrak S,
&&t\in\mathcal T,\\
&\mathbf S_0=\mathbf S^{\mathrm{init}}\in\mathfrak S.
\end{aligned}
\label{eq:7}
\end{equation}
The policy uses only the causal information \(\mathcal I_t\), and the constraint \(\pi(\mathcal I_t)\in\mathcal A_t\) ensures that each joint action is feasible. Although local feasibility separates across agents, the reward generally does not: the union in \eqref{eq:6} makes the benefit of one replacement depend on other agents' cache contents. Moreover, each action changes the cache state and the feasible replacements at subsequent slots. Problem \(\mathbf P\) is therefore a cooperative multi-agent sequential optimization problem with coupled rewards and locally constrained actions.

\subsection{Combinatorial Structure and Design Implications}

Let \(K_{b,t}\triangleq|\mathcal C_{b,t}|\). The joint cache-state and action spaces have cardinalities
\begin{equation}\label{eq:8}
|\mathfrak S|=\prod_{b\in\mathcal B}\binom{F}{C_b},
\qquad
|\mathcal A_t|=\prod_{b\in\mathcal B}(1+K_{b,t}C_b).
\end{equation}
Consider the largest benchmark scale, with \(B=40\) and \(C_b=40\). Even in the illustrative case where each agent has only one insertion candidate, the joint action space contains \(41^{40}\approx3.25\times10^{64}\) actions. Joint enumeration is therefore impractical for per-slot control. Each replacement also changes future cache states and service opportunities. When agents cover common users, the benefit of storing a file at one agent depends on the content held by the others. The policy must anticipate future demand and coordinate these coupled decisions without searching over joint action sequences.

These observations motivate three components in OAPC. First, a file representation and encoder transform each agent--file pair into a shared feature space. The resulting representations capture demand patterns that help anticipate future requests and allow the policy to operate across different configurations. Second, an overlap-aware aggregation module combines representations of the same file among agents serving common users. This enables local decisions to account for redundant and complementary cache content. Third, a parallel conditional decoder selects insertion and eviction actions from the current feasible sets. Its conditional structure preserves action validity, while parallel generation reduces inference overhead. The detailed architecture is presented in \autoref{sec:5METHOD}.

\section{OAPC: Structured Coordination and Parallel Decision-Making}\label{sec:5METHOD}

\subsection{Overall Architecture}

\begin{figure*}[!t]
    \centering
    \includegraphics[width=\textwidth]{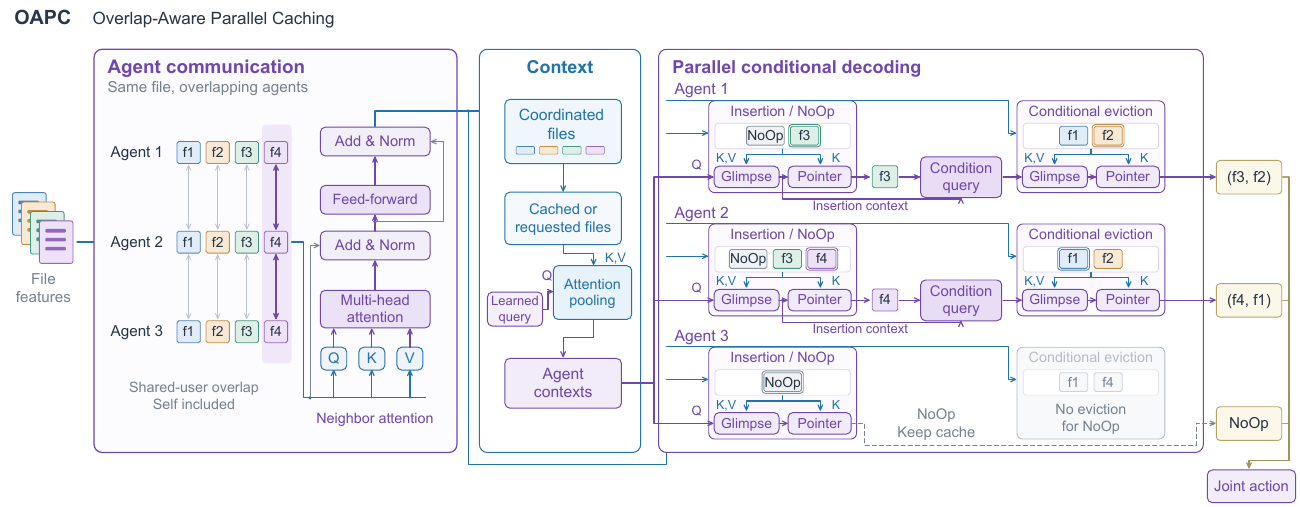}
    \caption{OAPC architecture and per-slot decision flow. The shared agent--file encoder represents cache availability and observed demand. Overlap-aware communication aggregates representations of the same file across agents with overlapping coverage. In parallel conditional decoding, attention pooling summarizes the coordinated representations of each agent's cached and requested files into an agent-level context for insertion selection. Each agent selects an insertion candidate or NoOp, followed by an eviction conditioned on the selected insertion when replacement is chosen.}
    \label{fig:method}
\end{figure*}

OAPC (Overlap-Aware Parallel Caching) is a centralized policy architecture for coordinated multi-agent cache replacement. It uses observed demand to anticipate subsequent requests, accounts for interactions among agents serving shared users, and selects feasible actions from variable-size local action spaces. As illustrated in \autoref{fig:method}, the architecture consists of a local representation module, an inter-agent coordination module, and a parallel action decoder.

The local representation module encodes cache availability, current demand, and temporal request recurrence for each agent–file pair. The coordination module aggregates representations of the same file across agents with overlapping coverage and pools them into local decision contexts. Conditioned on these contexts, the decoder selects either an insertion candidate or NoOp. If an insertion is chosen, it then selects a corresponding eviction. Actions are generated in parallel across agents, and all components are trained jointly using the cooperative return. \autoref{sec4.2}–\autoref{sec4.4} detail the three modules, \autoref{sec4.5} presents policy learning, and \autoref{sec4.6} analyzes feasibility and computational scaling. Algorithm~\ref{alg:oapc_action} summarizes action generation. The training pseudocode is provided in Appendix~D.

\subsection{Causal Agent–File Representation}\label{sec4.2}

A replacement decision must account for available content and the demand that the updated cache may serve. OAPC represents cache occupancy and observed demand at the agent–file level. This representation provides temporal evidence for future service decisions while preserving the correspondence between the same file at different agents.

For agent \(b\) and file \(f\), define the cache indicator \(\chi_{b,f,t}\triangleq\mathbf 1\{f\in S_{b,t}\}\). The current request count and its normalized load are
\begin{equation}
n_{b,f,t}\triangleq\sum_{u\in\mathcal U_b}\mathbf 1\{q_{u,t}=f\},
\qquad
\widehat n_{b,f,t}\triangleq
\frac{n_{b,f,t}}{\max(1,|\mathcal U_b|)}.
\label{eq:9}
\end{equation}
Current load distinguishes files requested by different numbers of covered users. To characterize temporal recurrence, let \(\mathcal W=\{w_1,\ldots,w_L\}\), with \(w_1<\cdots<w_L\), be the set of observation-window lengths. For each \(w\in\mathcal W\), define
\begin{equation}
\phi^{(w)}_{b,f,t}\triangleq
\frac1w\sum_{\tau=t-w+1}^{t}\mathbf 1\{n_{b,f,\tau}>0\}.
\label{eq:10}
\end{equation}
The window ends at the current slot, whose requests are available when selecting \(\mathbf a_t\). Thus, \eqref{eq:10} uses only information in \(\mathcal H_t\) and \(\mathbf Q_t\). It measures the fraction of slots with at least one local request for the file, complementing the current request multiplicity in \eqref{eq:9}. The input vector is
\begin{equation}
\mathbf x_{b,f,t}\triangleq
\bigl[\chi_{b,f,t},\widehat n_{b,f,t},
\phi^{(w_1)}_{b,f,t},\ldots,\phi^{(w_L)}_{b,f,t}\bigr]^{\mathsf T}.
\label{eq:11}
\end{equation}

The number and lengths of the windows, together with the construction of the available request history, are specified in \autoref{sec:Experimental Evaluation}. A shared encoder maps each vector into a local representation:
\begin{equation}
\mathbf h^{\mathrm{loc}}_{b,f,t}
=\operatorname{LN}\!\left(
\mathbf W_2\operatorname{GELU}(\mathbf W_1\mathbf x_{b,f,t}+\mathbf b_1)
+\mathbf b_2\right)\in\mathbb R^d.
\label{eq:12}
\end{equation}
Here, \(\operatorname{LN}\) denotes layer normalization. The encoder parameters are shared across agents and files.  The same encoder can therefore process different numbers of agents and files.

\subsection{Overlap-Aware File-Wise Coordination}

The service value of a cached file depends on current demand, its likely recurrence, and its availability in local and neighboring caches. OAPC uses file-wise attention across agents with overlapping coverage to incorporate this information into replacement decisions.

Let \(\mathcal N_b\triangleq\{b\}\cup\{b'\in\mathcal B:\{b,b'\}\in\mathcal E\}\). Including the agent itself preserves a valid attention neighborhood when it has no overlap neighbors. For head \(\ell\in\{1,\ldots,H\}\), with \(d_h=d/H\), queries, keys, and values are obtained by learned affine projections:
\begin{equation}\label{eq:13}
[\mathbf q^{(\ell)}_{b,f,t};\mathbf k^{(\ell)}_{b,f,t};\mathbf v^{(\ell)}_{b,f,t}]
=\mathbf W_{QKV}^{(\ell)}\mathbf h^{\mathrm{loc}}_{b,f,t}+\mathbf b_{QKV}^{(\ell)}.
\end{equation}
The stacked projection contains the query, key, and value transformations for head \(\ell\). Attention aggregates neighboring representations while keeping the file index fixed and combines the head outputs:
\begin{equation}
\begin{aligned}
\alpha^{(\ell)}_{b,b',f,t}
&=\frac{\exp\!\left((\mathbf q^{(\ell)}_{b,f,t})^{\mathsf T}
\mathbf k^{(\ell)}_{b',f,t}/\sqrt{d_h}\right)}
{\sum_{c\in\mathcal N_b}\exp\!\left((\mathbf q^{(\ell)}_{b,f,t})^{\mathsf T}
\mathbf k^{(\ell)}_{c,f,t}/\sqrt{d_h}\right)},
\quad b'\in\mathcal N_b,\\
\mathbf m_{b,f,t}
&=\mathbf W_O\operatorname{Concat}_{\ell=1}^{H}\!\left(
\sum_{b'\in\mathcal N_b}\alpha^{(\ell)}_{b,b',f,t}\mathbf v^{(\ell)}_{b',f,t}\right)+\mathbf b_O.
\end{aligned}
\label{eq:14}
\end{equation}
The message $\mathbf m_{b,f,t}$ summarizes the file $f$ demand and cache availability in the neighborhood, helping the decoder learn complementary replacement decisions. Residual connections and a position-wise feed-forward network produce the coordinated representation:
\begin{equation}
\begin{aligned}
\widetilde{\mathbf h}_{b,f,t}
&=\operatorname{LN}(\mathbf h^{\mathrm{loc}}_{b,f,t}+\mathbf m_{b,f,t}),\\
\mathbf h_{b,f,t}
&=\operatorname{LN}\!\left(\widetilde{\mathbf h}_{b,f,t}
+\operatorname{FFN}(\widetilde{\mathbf h}_{b,f,t})\right).
\end{aligned}
\label{eq:15}
\end{equation}

To condition an agent's replacement decision on its cached content and insertion opportunities, OAPC forms an agent-level context from the relevant-file set \(\mathcal P_{b,t}\triangleq S_{b,t}\cup\mathcal R_{b,t}\). Collect their coordinated representations as \(Z^{\mathrm{pool}}_{b,t}\triangleq(\mathbf h_{b,f,t})_{f\in\mathcal P_{b,t}}\). Attention pooling with a shared learned query \(\mathbf q^{\mathrm{pool}}\) gives
\begin{equation}
\mathbf c_{b,t}
=\operatorname{MHA}_{\mathrm{pool}}\!\left(
\mathbf q^{\mathrm{pool}},Z^{\mathrm{pool}}_{b,t},Z^{\mathrm{pool}}_{b,t}\right).
\label{eq:16}
\end{equation}
Here, \(\operatorname{MHA}(Q,K,V)\) denotes multi-head attention with query, key, and value inputs. Pooling combines the relevant file representations into a fixed-dimensional agent context, which supplies the query for insertion selection. The individual coordinated file representations \(\mathbf h_{b,f,t}\) are retained for scoring insertion and eviction choices.

\subsection{Parallel Conditional Action Decoding}\label{sec4.4}

Each agent must select either NoOp or a feasible insertion–eviction pair. OAPC implements this choice with two conditional pointers: an insertion pointer followed by an eviction pointer conditioned on the selected file. All agents execute these stages in parallel. Let \(\theta\) collect the trainable parameters of the entire architecture. During training, the decoder defines \(p_\theta(\mathbf a_t\mid\mathcal I_t)\) for sampling. During execution, greedy pointer selection defines the deterministic mapping \(\mathbf a_t=\pi_\theta(\mathcal I_t)\) introduced in \autoref{sec3}.

\subsubsection{Insertion selection}

Enumerate the complete candidate set as \(\mathcal C_{b,t}=\{f_{b,t}^{(1)},\ldots,f_{b,t}^{(K_{b,t})}\}\). Define the insertion-token collection \(Z^{\mathrm{ins}}_{b,t}=(\mathbf z_{b,0,t},\ldots,\mathbf z_{b,K_{b,t},t})\), where \(\mathbf z_{b,0,t}=\mathbf e^{\mathrm{NoOp}}\) is a shared learned NoOp token and \(\mathbf z_{b,j,t}=\mathbf h_{b,f_{b,t}^{(j)},t}\) for \(j>0\).

An attention glimpse refines the agent context \(\mathbf c_{b,t}\) by attending to the insertion-token collection \(Z^{\mathrm{ins}}_{b,t}\):
\begin{equation}\label{eq:17}
\begin{aligned}
\mathbf u_{b,t}&=\operatorname{LN}^{(1)}\!\left(\mathbf c_{b,t}+
\operatorname{MHA}(\mathbf c_{b,t},Z^{\mathrm{ins}}_{b,t},Z^{\mathrm{ins}}_{b,t})\right),\\
\mathbf g^{\mathrm{ins}}_{b,t}
&=\operatorname{LN}^{(2)}\!\left(\mathbf u_{b,t}+\operatorname{FFN}(\mathbf u_{b,t})\right).
\end{aligned}
\end{equation}
The pointer projects this context and each insertion token, computes their compatibility, and normalizes the clipped scores:
\begin{equation}
\begin{aligned}
\ell^{\mathrm{ins}}_{b,j,t}
&=\kappa\tanh\!\left(
\frac{(\mathbf W_Q^{\mathrm{ins}}\mathbf g^{\mathrm{ins}}_{b,t})^{\mathsf T}
(\mathbf W_K^{\mathrm{ins}}\mathbf z_{b,j,t})}{\sqrt d}\right),\\
p^{\mathrm{ins}}_{\theta,b,t}(j\mid\mathcal I_t)
&=\left[\operatorname{softmax}\!\left((\ell^{\mathrm{ins}}_{b,i,t})_{i=0}^{K_{b,t}}\right)\right]_j,
\quad j\in\{0,\ldots,K_{b,t}\}.
\end{aligned}
\label{eq:18}
\end{equation}
Here, \(\kappa>0\) controls logit clipping, and softmax normalizes over NoOp and all legal insertion candidates. If \(K_{b,t}=0\), the only choice is NoOp.

\subsubsection{Conditional eviction selection}

For a selected insertion index \(j>0\), the eviction query combines the insertion context with the selected file representation:
\begin{equation}
\mathbf q^{\mathrm{ev}}_{b,t}(j)
=\operatorname{LN}\!\left(
\mathbf W_{\mathrm{ev}}
[\mathbf g^{\mathrm{ins}}_{b,t};\mathbf z_{b,j,t}]+\mathbf b_{\mathrm{ev}}
\right).
\label{eq:19}
\end{equation}
Enumerate the cached files as \((s_{b,1,t},\ldots,s_{b,C_b,t})\), and define eviction tokens \(\mathbf y_{b,z,t}=\mathbf h_{b,s_{b,z,t},t}\). The eviction context \(\mathbf g^{\mathrm{ev}}_{b,t}(j)\) is obtained using the same attention–residual formulation as the insertion glimpse, with \(\mathbf q^{\mathrm{ev}}_{b,t}(j)\) as the query and the eviction-token collection \(Z^{\mathrm{ev}}_{b,t}\triangleq(\mathbf y_{b,1,t},\ldots,\mathbf y_{b,C_b,t})\) as keys and values. A separate pointer then scores the cache slots:
\begin{equation}
\begin{aligned}
\ell^{\mathrm{ev}}_{b,z,t}(j)
&=\kappa\tanh\!\left(
\frac{
(\mathbf W_Q^{\mathrm{ev}}\mathbf g^{\mathrm{ev}}_{b,t}(j))^{\mathsf T}
(\mathbf W_K^{\mathrm{ev}}\mathbf y_{b,z,t})
}{\sqrt d}
\right),\\
p^{\mathrm{ev}}_{\theta,b,t}(z\mid j,\mathcal I_t)
&=\left[
\operatorname{softmax}\!\left(
(\ell^{\mathrm{ev}}_{b,i,t}(j))_{i=1}^{C_b}
\right)
\right]_z,\\[-1mm]
&\hspace{12mm} z\in\{1,\ldots,C_b\}.
\end{aligned}
\label{eq:20}
\end{equation}
The selected slot identifies the file \(s_{b,z,t}\) to remove. For NoOp, no eviction decision contributes to the action or its log-probability. Conditioning the second pointer on the insertion enables it to evaluate which cached file to replace in the context of the proposed new content.

\subsubsection{Joint action generation}

The local training distribution over the feasible actions is
\begin{equation}
\begin{aligned}
&p_{\theta,b}(a_{b,t}\mid\mathcal I_t)\\
&={}
\begin{cases}
p^{\mathrm{ins}}_{\theta,b,t}(0\mid\mathcal I_t),
&a_{b,t}=\mathrm{NoOp},\\
p^{\mathrm{ins}}_{\theta,b,t}(j\mid\mathcal I_t)
p^{\mathrm{ev}}_{\theta,b,t}(z\mid j,\mathcal I_t),
&\\[-1mm]
&a_{b,t}=(f_{b,t}^{(j)},s_{b,z,t}).
\end{cases}
\end{aligned}
\label{eq:21}
\end{equation}
Given the causal input, agent-wise sampling factorizes as
\begin{equation}
p_\theta(\mathbf a_t\mid\mathcal I_t)
=\prod_{b\in\mathcal B}p_{\theta,b}(a_{b,t}\mid\mathcal I_t).
\label{eq:22}
\end{equation}
Although \eqref{eq:22} factorizes across agents conditional on the input, each local distribution incorporates neighbor information, and all agents share the cooperative training return. The joint log-probability \(\log p_\theta(\mathbf a_t\mid\mathcal I_t)\) from \eqref{eq:22} is used for policy learning.

At execution, agent \(b\) selects \(j^*_{b,t}=\arg\max_j p^{\mathrm{ins}}_{\theta,b,t}(j\mid\mathcal I_t)\). If \(j^*_{b,t}>0\), it selects \(z^*_{b,t}=\arg\max_z p^{\mathrm{ev}}_{\theta,b,t}(z\mid j^*_{b,t},\mathcal I_t)\); otherwise, it chooses NoOp. These stage-wise greedy choices define \(\pi_\theta(\mathcal I_t)\). Their conditional dependence is within each agent, so no agent must wait for another agent's selected action before decoding its own.

Algorithm~\ref{alg:oapc_action} summarizes per-slot action generation in sampling and greedy modes. The environment applies the joint action and evaluates the updated caches using the next requests, as specified in Section~\ref{sec3}.

\begin{algorithm}[!t]
\caption{OAPC Joint Action Generation at Slot $t$}
\label{alg:oapc_action}
\begin{algorithmic}[1]
\Require Causal information $\mathcal I_t$;
         parameters $\theta$;
         decoding mode (sampling or greedy)
\Ensure Feasible joint action $\mathbf a_t$;
        joint log-probability in sampling mode

\State $\triangleright$ \textbf{Step 1: Local Representation}
\State Construct $\mathbf x_{b,f,t}$ for all agent--file
       pairs using \eqref{eq:9}--\eqref{eq:11}
\State Encode the features into
       $\mathbf h^{\mathrm{loc}}_{b,f,t}$ using \eqref{eq:12}

\State $\triangleright$ \textbf{Step 2: Inter-Agent Coordination}
\State Apply  overlap-aware file-wise attention
       using \eqref{eq:14}--\eqref{eq:15}
\State Pool relevant file representations to obtain
       $\mathbf c_{b,t}$ for every agent using \eqref{eq:16}

\State $\triangleright$ \textbf{Step 3: Parallel Conditional Decoding}
\ForAll{$b \in \mathcal B$ \textbf{in parallel}}
    \State Construct the complete insertion candidate set
           $\mathcal C_{b,t}=\mathcal R_{b,t}\setminus S_{b,t}$
    \State Compute the insertion/NoOp distribution using \eqref{eq:18}
    \State Select index $j_{b,t}$ by sampling or greedy selection
    \If{$j_{b,t}=0$}
        \State $a_{b,t}\gets\mathrm{NoOp}$
    \Else
        \State Compute the conditional eviction distribution
               using \eqref{eq:19}--\eqref{eq:20}
        \State Select $z_{b,t}$ by sampling or greedy selection
        \State $a_{b,t}\gets
               \bigl(f_{b,t}^{(j_{b,t})},s_{b,z_{b,t},t}\bigr)$
    \EndIf
\EndFor
\State Assemble $\mathbf a_t=(a_{1,t},\ldots,a_{B,t})$
\If{decoding mode is sampling}
    \State Compute $\log p_\theta(\mathbf a_t\mid\mathcal I_t)$
           using \eqref{eq:21}--\eqref{eq:22}
    \State \Return $\mathbf a_t$ and
           $\log p_\theta(\mathbf a_t\mid\mathcal I_t)$
\EndIf
\State \Return $\mathbf a_t$
\end{algorithmic}
\end{algorithm}

\subsection{Cooperative Policy Learning}\label{sec4.5}

OAPC uses a multi-rollout policy-gradient procedure with an instance-wise shared baseline. For each training instance \(n\in\{1,\ldots,N\}\), generate \(M\geq2\) rollouts under the same coverage relation, initial caches, and request trajectory. Sampled actions yield different cache trajectories, allowing their cooperative returns to be compared within the same instance. Let \(R_{nm}\triangleq T^{-1}\sum_{t=0}^{T-1}r_{nmt}\) denote the average cooperative hit rate of rollout \(m\). Its advantage relative to the mean return of all rollouts is
\begin{equation}
\widehat A_{nm}=R_{nm}-\frac1M\sum_{m'=1}^{M}R_{nm'}.
\label{eq:23}
\end{equation}

Writing \(\mathcal I_{nmt}\) for the information available along rollout \((n,m)\), the policy loss is
\begin{equation}
\mathcal L(\theta)
=-\frac1{NM}\sum_{n=1}^{N}\sum_{m=1}^{M}
\operatorname{sg}(\widehat A_{nm})
\sum_{t=0}^{T-1}\log p_\theta(\mathbf a_{nmt}\mid\mathcal I_{nmt}),
\label{eq:24}
\end{equation}
where \(\operatorname{sg}\) denotes stop-gradient. Positive advantages encourage the sampled trajectories, while negative advantages discourage them. The same trajectory-level advantage weights every agent's decisions, linking local replacements to their combined service outcome over the horizon. Algorithm 2 in Appendix~D summarizes one training iteration.

\subsection{Feasibility and Computational Efficiency}\label{sec4.6}
OAPC satisfies the constraints in problem $\mathbf P$ by construction. At each slot, agent $b$ selects NoOp or an insertion from $\mathcal C_{b,t}=\mathcal R_{b,t}\setminus S_{b,t}$ and, when inserting, evicts one file from $S_{b,t}$. Each local action therefore belongs to $\mathcal A_{b,t}$ and preserves $|S_{b,t+1}|=C_b$. All decisions use only causal information. These guarantees hold under both sampling and greedy decoding.

File-wise attention restricts information aggregation to overlap neighbors. The decoder scores $1+K_{b,t}$ insertion options and, when replacement is selected, $C_b$ eviction slots, avoiding enumeration of the $1+K_{b,t}C_b$ feasible local actions. Each decoding stage operates in parallel across agents. Restricted aggregation and parallel, factorized action selection reduce per-slot computation and contribute to low joint-decision latency. The shared feature maps and pointer parameters are independent of the system-scale configuration, allowing the same architecture to process variable-size inputs and feasible action sets. Its empirical performance and inference latency are evaluated in \autoref{sec:Experimental Evaluation}.
\section{Experimental Evaluation}\label{sec:Experimental Evaluation}

The experiments assess whether OAPC maintains effective cooperative replacement with low inference overhead as the network scales. Scenario-specific policies are first compared on small- and medium-scale benchmarks, followed by larger cooperative networks. A frozen policy is then evaluated under unseen operating configurations to examine transfer without retraining. Finally, ablation experiments assess the contributions of the proposed components.
\begin{figure*}[!t]
    \centering
    \includegraphics[width=\textwidth]{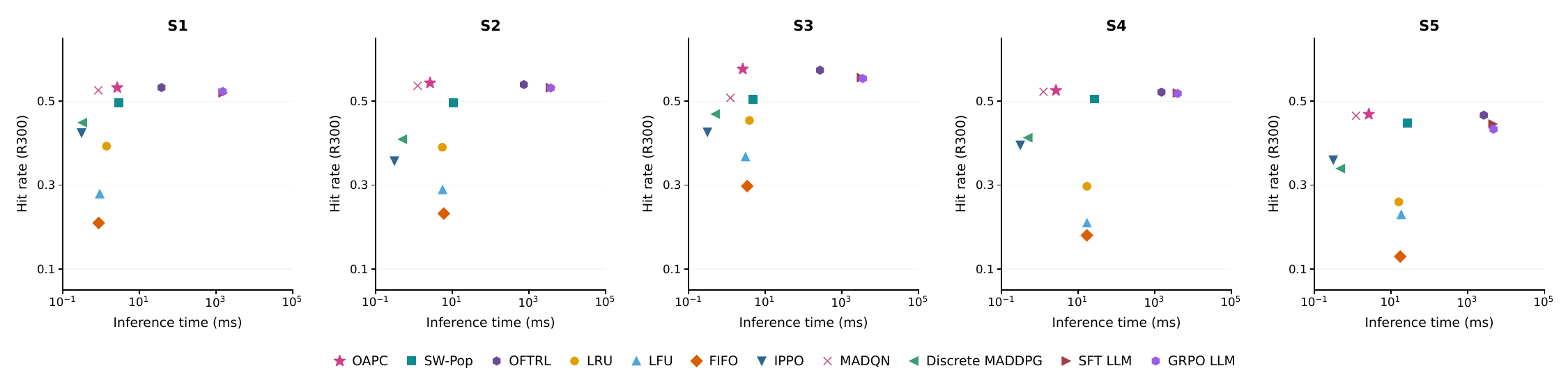}
    \caption{Cooperative caching quality--latency comparison on S1--S5. Each point pairs $R_{300}$ with mean joint-decision latency over test realizations. The horizontal axis is logarithmic. Higher and farther left is better.}
    \label{fig:rate_versus_latency}
\end{figure*}
\begin{table}[h]
    \centering
    \caption{Cooperative edge caching benchmark configurations. $B$, $U$, and $F$ denote the numbers of agents, users, and files, respectively. $C$ denotes the cache capacity of each agent in files.}
    \label{tab:benchmark_configurations}
    \begin{tabular}{lcccc}
        \toprule
        Scenario & $B$ & $U$ & $F$ & $C$ \\
        \midrule
        S1     & 2  & 20  & 100  & 10 \\
        S2     & 5  & 40  & 100  & 10 \\
        S3     & 5  & 20  & 100  & 10 \\
        S4     & 5  & 100 & 100  & 10 \\
        S5     & 5  & 100 & 200  & 10 \\
        \midrule
        Scale1 & 20 & 200 & 1000 & 20 \\
        Scale2 & 30 & 300 & 1500 & 30 \\
        Scale3 & 40 & 400 & 2000 & 40 \\
        \bottomrule
    \end{tabular}
\end{table}
\subsection{Experimental Setup}
\subsubsection{Network scenarios and evaluation protocol}

\autoref{tab:benchmark_configurations} summarizes the eight benchmark configurations. Agents are placed on a spatial grid, and users are distributed throughout the service region. Coverage is determined by proximity, with nearest-neighbor assignments ensuring that every user can access an agent and every agent serves at least one user. A user can obtain a requested file from any covering agent that caches it. The benchmarks range from small networks with limited overlap to larger networks with more extensive shared coverage, where replacement decisions are more strongly coupled. Appendix~E reports the proportion of users covered by multiple agents.

Requests follow a grouped-Zipf model that represents heterogeneous user preferences, with a default exponent of $\alpha=1.2$. Each trace includes a request-history prefix of $T_{\mathrm h}=1000$ slots before the first decision. At the initial decision slot, each agent's cache is randomly populated with $C_b$ distinct files and is therefore full.  OAPC uses $L=3$ observation windows with lengths $\mathcal W=\{10,100,1000\}$ slots. Evaluation then proceeds for $T=300$ decision slots under the replacement constraints in \autoref{sec3}.

\subsubsection{Compared methods and training}

The baselines comprise classical replacement rules and online optimization, multi-agent reinforcement learning, and LLM controllers. All implementations follow the admissible insertion sets and synchronous update protocol defined in \autoref{sec3}, allowing at most one replacement per agent per slot.

\textbf{Classical rules and online optimization.}
LRU, FIFO, and LFU select evictions using recency, insertion order, and request frequency, respectively. SW-Pop estimates popularity from a sliding window of observed requests and performs a replacement only when a legal insertion candidate has higher estimated popularity than the selected cached file. OFTRL \cite{mhaisen_online_2022} uses optimistic online learning to optimize cache placement. Its fractional solution is mapped to a feasible replacement under the present action constraints.

\textbf{Multi-agent reinforcement learning.}
MADQN \cite{dassanayake_multi-agent_2024} uses independent Q-networks to evaluate acceptance versus rejection of each legal cache-slot--requested-file replacement. It incorporates topology-weighted neighbor-Q exchange and learns from local shaped rewards. Execution selects the pair with the greatest positive replacement advantage, or NoOp otherwise. IPPO adapts the PPO objective \cite{schulman_proximal_2017} using a shared actor and local value network across homogeneous agents. Each agent acts on its local observation, including neighboring-cache information, and learns from a shared global reward. Discrete MADDPG follows centralized training with decentralized execution \cite{lowe_multi-agent_2020}, using independent categorical actors and centralized critics. Masked Gumbel-softmax supports discrete-action training. For large-scale scenarios, per-agent observation--action projections reduce the centralized critics' input dimension. All three implementations apply CEC-specific legality masks, and these adaptations preserve their respective learning mechanisms.

\textbf{LLM controllers.}
SFT LLM \cite{yang_cooperative_2026} learns structured replacement actions from expert demonstrations. GRPO LLM \cite{yang_cooperative_2026} further optimizes the SFT-initialized controller using group-relative rewards. Both controllers receive current requests, observed history, and cache states. Their generated decisions are parsed and validated before execution.

OAPC is trained separately for each benchmark configuration and evaluated using greedy decoding. The generalization experiments reuse a single frozen checkpoint trained on Scale1 without further optimization.

\subsubsection{Evaluation metrics}

The primary metric is the prefix-average cooperative cache hit rate. For an individual test realization, it is defined as
$R_t=\frac{1}{t}\sum_{\tau=0}^{t-1}r_{\tau},$
where $r_{\tau}$ is the cooperative cache hit rate at decision slot $\tau$. Thus, $R_t$ summarizes performance over the first $t$ decisions.
Inference latency measures the time from policy input processing to the generation of an executable joint action. For LLM controllers, this includes prompt processing, text generation, and action parsing and validation. Model and data loading are excluded, as are environment updates, hit-rate computation, and result recording. Reported latency is averaged over all evaluation slots across the three frozen test realizations.

\subsection{Small and Medium-Scale Performance}

\begin{table}[!t]
    \centering
    \caption{Prefix-average cooperative hit rate \(R_{300}\) on scenarios S1–S5, averaged over three test realizations. Higher is better. Bold marks the best value in each scenario.}
    \label{tab:s1-s5}
    \begin{tabular}{lccccc}
        \toprule
        Method & S1 & S2 & S3 & S4 & S5 \\
        \midrule
        LRU             & 0.3927 & 0.3901 & 0.4541 & 0.2972 & 0.2600 \\
        FIFO            & 0.2099 & 0.2322 & 0.2975 & 0.1804 & 0.1299 \\
        LFU             & 0.2789 & 0.2891 & 0.3673 & 0.2099 & 0.2296 \\
        SW-Pop          & 0.4956 & 0.4966 & 0.5042 & 0.5051 & 0.4481 \\
        OFTRL           & \textbf{0.5323} & 0.5395 & 0.5737 & 0.5213 & 0.4666 \\
        \midrule
        MADQN           & 0.5257 & 0.5366 & 0.5078 & 0.5225 & 0.4651 \\
        IPPO            & 0.4244 & 0.3577 & 0.4263 & 0.3954 & 0.3599 \\
        Discrete MADDPG & 0.4488 & 0.4092 & 0.4691 & 0.4129 & 0.3395 \\
        \midrule
        SFT LLM         & 0.5197 & 0.5321 & 0.5561 & 0.5193 & 0.4456 \\
        GRPO LLM        & 0.5229 & 0.5314 & 0.5538 & 0.5180 & 0.4331 \\
        \midrule
        OAPC            & 0.5322 & \textbf{0.5434} & \textbf{0.5766}
                        & \textbf{0.5255} & \textbf{0.4688} \\
        \bottomrule
    \end{tabular}
\end{table}

\autoref{tab:s1-s5} reports cooperative cache hit rates on S1--S5, and \autoref{fig:rate_versus_latency} shows their relationship with mean joint-decision latency. OAPC achieves the highest hit rate in four scenarios and differs from OFTRL by only 0.01 percentage points in S1. Its mean decision latency remains within 2.594--2.643~ms across all five configurations, combining strong replacement quality with consistently low inference overhead. Detailed latency values are provided in Table~$\mathrm{VI}$ in Appendix~A.

\textbf{Comparison with classical rules and online optimization.}
OAPC outperforms all four local replacement rules in every scenario. Compared with OFTRL, it achieves competitive hit rates but incurs substantially greater computational cost. OAPC improves on OFTRL by 0.22--0.42 percentage points in S2--S5, with approximately 14--992 times faster inference across S1--S5. The contrast is particularly pronounced in S5, where OFTRL requires approximately 2.60~s per decision compared with 2.626~ms for OAPC. Moreover, OAPC retains the highest hit rate in both S4 and S5 as the catalog doubles at unchanged cache capacity.

\textbf{Comparison with multi-agent reinforcement learning.}
OAPC achieves higher hit rates than MADQN, IPPO, and Discrete MADDPG throughout S1--S5. MADQN is the strongest of these baselines, with OAPC providing gains of 0.30--6.88 percentage points. The reinforcement-learning baselines have lower inference latency, but OAPC delivers better replacement quality with a decision time of approximately 2.6~ms. Its demand representations and overlap-aware communication support coordinated replacement, and parallel conditional decoding keeps the associated decision overhead low.

\textbf{Comparison with LLM controllers.}
OAPC surpasses both SFT LLM and GRPO LLM in hit rate across all five scenarios. The latency difference is also substantial: the LLM controllers require approximately 1.49--4.68~s per joint decision, compared with approximately 2.6~ms for OAPC. As illustrated in \autoref{fig:rate_versus_latency}, OAPC therefore improves replacement quality while reducing decision latency by more than two orders of magnitude. 

\subsection{Large-Scale Performance}

Scale1--Scale3 extend the evaluation to larger networks with more extensive overlapping coverage and larger file catalogs. These configurations increase both the number of coupled decisions and the replacement choices available to each agent, testing whether OAPC can sustain effective coordination with low inference overhead.

\autoref{tab:large_scale} shows that OAPC achieves the highest cooperative hit rate at all three scales. MADQN is the strongest baseline on Scale1 and Scale3, whereas SW-Pop performs best among the baselines on Scale2. OAPC improves on the respective strongest baselines by 3.45--4.24 percentage points, demonstrating a consistent advantage as the system expands.

\begin{table}[!t]
    \centering
    \caption{Cooperative cache hit rate $R_{300}$ on Scale1--Scale3. Bold indicates the best result in each scenario.}
    \label{tab:large_scale}
    \begin{tabular}{lccc}
        \toprule
        Method & Scale1 & Scale2 & Scale3 \\
        \midrule
        LRU             & 0.2187 & 0.2355 & 0.2125 \\
        FIFO            & 0.1845 & 0.2159 & 0.2167 \\
        LFU             & 0.2132 & 0.2435 & 0.2310 \\
        SW-Pop          & 0.5272 & 0.5660 & 0.5703 \\
        OFTRL           & N/A    & N/A    & N/A    \\
        \midrule
        MADQN           & 0.5291 & 0.5617 & 0.5745 \\
        IPPO            & 0.3460 & 0.4902 & N/A    \\
        Discrete MADDPG & 0.4523 & N/A    & N/A    \\
        \midrule
        SFT LLM         & N/A    & N/A    & N/A    \\
        GRPO LLM        & N/A    & N/A    & N/A    \\
        \midrule
        OAPC            & \textbf{0.5636} & \textbf{0.6041} & \textbf{0.6169} \\
        \bottomrule
    \end{tabular}
\end{table}

The latency results in \autoref{tab:inference-latency-large} complement these quality gains. OAPC produces decisions faster than both MADQN and SW-Pop at every scale. On Scale3, it requires approximately half the inference time of MADQN while achieving a higher hit rate. IPPO and Discrete MADDPG provide faster inference but achieve substantially lower hit rates. OAPC thus combines effective cooperative replacement with efficient joint-action generation.

N/A indicates that excessive computational overhead or memory and context requirements prevented a complete valid evaluation. Specific reasons are provided in Appendix~F. OAPC remains effective across all three configurations through shared agent--file processing and overlap-aware coordination. Its parallel conditional decoder selects feasible replacements without enumerating local replacement pairs or joint actions, keeping decision overhead low as the network scales.

\begin{table}[!t]
    \centering
    \caption{Mean joint-decision latency (ms) on Scale1--Scale3. Lower values indicate faster inference.}
    \label{tab:inference-latency-large}
    \begin{tabular}{lccc}
        \toprule
        Method & Scale1 & Scale2 & Scale3 \\
        \midrule
        LRU             & 95.187  & 138.023 & 238.863 \\
        FIFO            & 94.274  & 140.505 & 238.386 \\
        LFU             & 95.809  & 136.189 & 237.193 \\
        SW-Pop          & 141.074 & 213.403 & 383.554 \\
        OFTRL           & N/A     & N/A     & N/A     \\
        \midrule
        MADQN           & 3.105   & 5.717   & 16.568  \\
        IPPO            & 0.315   & 0.321   & N/A     \\
        Discrete MADDPG & 1.378   & N/A     & N/A     \\
        \midrule
        SFT LLM         & N/A     & N/A     & N/A     \\
        GRPO LLM        & N/A     & N/A     & N/A     \\
        \midrule
        OAPC            & 2.678   & 4.900   & 8.299   \\
        \bottomrule
    \end{tabular}
\end{table}

\begin{figure*}[!ht]
    \centering
    \includegraphics[width=\textwidth]{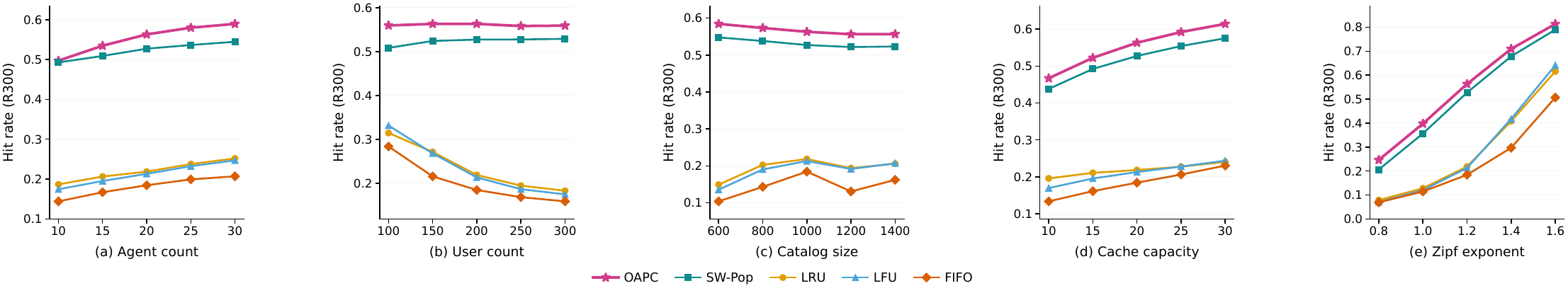}
    \caption{Zero-shot generalization of OAPC: (a) agent count, (b) user count, (c) catalog size, (d) cache capacity, and (e) Zipf exponent. Each subfigure varies one configuration parameter while the remaining parameters retain their Scale1 values.}
\label{fig:zero_shot_generalization}
\end{figure*}
\subsection{Zero-Shot Generalization}
\begin{table}[h]
    \centering
    \caption{Source configuration and target values for zero-shot generalization. One factor changes per sweep. The remaining parameters retain their source values. All sweeps reuse the frozen Scale1 policy without retraining.}
    \label{tab:parameter_settings}
    \begin{tabular}{lcc}
        \toprule
        Parameter & Default value & Evaluated values \\
        \midrule
        Agent count $B$       & 20   & 10, 15, 20, 25, 30 \\
        User count $U$        & 200  & 100, 150, 200, 250, 300 \\
        Catalog size $F$      & 1000 & 600, 800, 1000, 1200, 1400 \\
        Cache capacity $C$    & 20   & 10, 15, 20, 25, 30 \\
        Zipf exponent $\alpha$ & 1.2 & 0.8, 1.0, 1.2, 1.4, 1.6 \\
        \bottomrule
    \end{tabular}
\end{table}
We evaluate whether a policy trained on Scale1 can be reused when the operating configuration changes. Its parameters are frozen, and one factor is varied at a time while the remaining parameters retain their source values. \autoref{tab:parameter_settings} lists the five sweeps, which comprise 21 distinct configurations because they share the source configuration. Each configuration is evaluated on three
test realizations. OAPC is compared with LRU, FIFO, LFU, and SW-Pop, which operate directly on target instances without training. Other learned controllers either require retraining for the changed dimensions or incur unacceptable large-scale inference and training costs. The sweep results are presented in \autoref{fig:zero_shot_generalization}, with the detailed numerical values deferred to Appendix~B.

 \textbf{\autoref{fig:zero_shot_generalization}(a) examines transfer across agent populations.}
    OAPC remains the best-performing method throughout the sweep, and its advantage over SW-Pop increases from 0.45 percentage points at B=10 to 4.48 percentage points at B=30. Additional agents increase the number of overlapping coverage relationships and hence the need for coordination. The overlap-aware communication module can exploit these additional interactions without agent-specific parameters or retraining.

 \textbf{\autoref{fig:zero_shot_generalization}(b) examines transfer across user populations.}
    OAPC maintains a hit rate between 0.5582 and 0.5630, with a 3.02–5.11 percentage-point advantage over SW-Pop at the sweep endpoints. This limited variation indicates that the learned policy remains effective under changes in user load within the tested range. Demand aggregation allows the controller to process different user populations through the same file-level decision representation.

 \textbf{\autoref{fig:zero_shot_generalization}(c) examines transfer across catalog sizes.}
    As the catalog expands, the hit rate decreases because each fixed-size cache must serve a larger content set.  OAPC retains an advantage of 3.35–3.67 percentage points over SW-Pop across the sweep. Its file-based representations and candidate-selection interface allow the frozen model to process different catalog sizes without resizing a catalog-specific output layer, while preserving its replacement-quality advantage.

 \textbf{\autoref{fig:zero_shot_generalization}(d) examines transfer across cache capacities.}
     OAPC's hit rate increases from 0.4670 to 0.6141 as capacity grows from 10 to 30 files per agent, and it outperforms SW-Pop by 2.88–3.89 percentage points across the sweep. Larger caches reduce eviction pressure, while smaller caches place greater importance on which content is retained. OAPC handles both regimes using the same trained parameters, despite changes in the number of possible eviction choices.

 \textbf{\autoref{fig:zero_shot_generalization}(e) examines transfer across demand concentration.}
    Higher exponents concentrate requests on fewer files, improving cache hit rates for all methods. OAPC remains ahead of all four baselines from relatively diffuse to highly concentrated demand, with endpoint gains of 4.02 and 2.38 percentage points over SW-Pop. The frozen policy therefore transfers across demand distributions as well as changes in input size. Across the complete generalization suite, OAPC achieves the highest hit rate among the evaluated methods without target-specific parameter updates.

\subsection{Ablation Study}
We ablate three components of OAPC while keeping the training data, optimization procedure, and evaluation protocol unchanged. OAPC-Full is the complete model. w/o Communication removes the overlap-aware exchange between agents, w/o History removes historical demand features, and Independent Eviction makes eviction independent of the selected insertion.
\begin{figure}[t]
    \centering
    \includegraphics[width=\columnwidth]{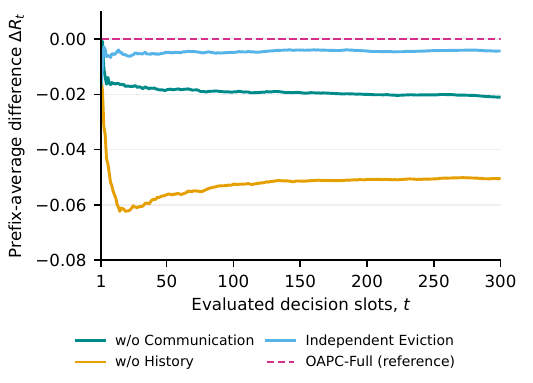}
    \caption{Component ablation study on Scale1. Curves report the prefix-average hit-rate difference \(\Delta R_t = R_t^{\mathrm{variant}} - R_t^{\mathrm{OAPC\text{-}Full}}\). The dashed zero line represents the OAPC-Full baseline, and negative values indicate a loss. Note that removing history or communication causes larger losses than removing insertion conditioning from eviction.}
    \label{fig:ablation_results}
\end{figure}
The ablation metric is defined as

\begin{equation}
    \Delta R_t=R_t^{\mathrm{variant}}-R_t^{\mathrm{OAPC\text{-}Full}}.
\end{equation}

Negative values indicate a loss relative to the complete model. \autoref{fig:ablation_results} shows clear and persistent deviations when communication or history is removed. Communication enables an agent to condition replacement on overlapping agents, while history provides demand evidence beyond the current request. The independent-eviction variant remains much closer to OAPC-Full. This indicates that insertion conditioning contributes less to aggregate hit rate than communication or history in this setting. A plausible explanation is that eviction often favors persistently unpopular content regardless of the selected insertion. Detailed checkpoint results are provided in Appendix~C.

\section{Conclusion}
This paper presented OAPC, an overlap-aware parallel policy for reactive cooperative cache replacement. OAPC communicates file-level representations over an interaction graph and uses shared pointer decoders to select legal insertion and conditional eviction actions from variable-size local sets. The design addresses a broader challenge in multi-agent optimization: agents must coordinate through structured interactions while producing feasible local decisions without enumerating the joint action space. Experiments show that OAPC combines strong cooperative hit rates with millisecond-level decision latency and remains effective when the operating configuration changes, demonstrating a practical route to scalable cooperative decision making.

\bibliographystyle{IEEEtran}

\bibliography{1refs}

\clearpage
\appendices

\section{Inference Latency on S1--S5}\label{app:latency}

Table~\ref{tab:latency_s1_s5} reports the mean time to produce one joint replacement decision on S1--S5. Each value averages the 300 per-slot policy timings from each of three frozen test realizations. The timing excludes environment transitions, cache updates, and hit-rate evaluation. The corresponding cooperative hit rates are reported in the main text.

\begin{table}[H]
    \centering
    \caption{Mean joint-decision latency (ms) on S1--S5, averaged over three 300-slot test realizations. Lower is better. Timing excludes environment transitions and hit-rate evaluation; the associated hit rates appear in Table~$\mathrm{II}$.}
    \label{tab:latency_s1_s5}
    \resizebox{\columnwidth}{!}{%
    \begin{tabular}{cccccc}
        \toprule
        Method & S1 & S2 & S3 & S4 & S5 \\
        \midrule
        LRU             & 1.391  & 5.492    & 3.874    & 16.884   & 15.934 \\
        FIFO            & 0.867  & 5.990    & 3.398    & 16.879   & 17.330 \\
        LFU             & 0.926  & 5.578    & 3.050    & 17.005   & 18.390 \\
        SW-Pop          & 2.923  & 10.552   & 4.848    & 26.751   & 27.046 \\
        OFTRL           & 37.693 & 735.668  & 268.353  & 1486.930 & 2604.335 \\
        \midrule
        MADQN           & 0.849  & 1.252    & 1.237    & 1.251    & 1.220 \\
        IPPO            & 0.311  & 0.309    & 0.311    & 0.309    & 0.311 \\
        Discrete MADDPG & 0.329  & 0.503    & 0.503    & 0.491    & 0.480 \\
        \midrule
        SFT LLM         & 1500.053 & 3592.648 & 3178.601 & 3794.659 & 4477.336 \\
        GRPO LLM        & 1492.343 & 3686.328 & 3496.446 & 3930.791 & 4677.152 \\
        \midrule
        OAPC            & 2.639  & 2.621    & 2.594    & 2.643    & 2.626 \\
        \bottomrule
    \end{tabular}%
    }
\end{table}

\section{Zero-Shot Generalization Results}\label{app:generalization}

Tables~\ref{tab:generalization_b}--\ref{tab:generalization_alpha} give the numerical values underlying the five generalization figures. Only one configuration parameter changes within each sweep. OAPC uses one frozen Scale1 policy throughout. The four rule-based methods operate on each target configuration without training. The source configuration is shared by all sweeps and is counted once among the 21 distinct evaluated configurations. All entries are three-realization means of $R_{300}$.

\begin{table}[H]
    \centering
    \caption{Zero-shot cooperative hit rate $R_{300}$ as agent count $B$ varies.}
    \label{tab:generalization_b}
    \begin{tabular}{cccccc}
        \toprule
        Agent count ($B$) & OAPC & SW-Pop & LRU & LFU & FIFO \\
        \midrule
        10 & 0.4972 & 0.4927 & 0.1868 & 0.1745 & 0.1442 \\
        15 & 0.5346 & 0.5089 & 0.2064 & 0.1952 & 0.1670 \\
        20 & 0.5630 & 0.5272 & 0.2187 & 0.2132 & 0.1845 \\
        25 & 0.5798 & 0.5364 & 0.2377 & 0.2324 & 0.1993 \\
        30 & 0.5894 & 0.5446 & 0.2518 & 0.2469 & 0.2071 \\
        \bottomrule
    \end{tabular}
\end{table}

\begin{table}[H]
    \centering
    \caption{Zero-shot cooperative hit rate $R_{300}$ as user count $U$ varies.}
    \label{tab:generalization_u}
    \begin{tabular}{cccccc}
        \toprule
        User count ($U$) & OAPC & SW-Pop & LRU & LFU & FIFO \\
        \midrule
        100 & 0.5595 & 0.5084 & 0.3145 & 0.3314 & 0.2837 \\
        150 & 0.5630 & 0.5242 & 0.2713 & 0.2680 & 0.2155 \\
        200 & 0.5630 & 0.5272 & 0.2187 & 0.2132 & 0.1845 \\
        250 & 0.5582 & 0.5275 & 0.1944 & 0.1864 & 0.1682 \\
        300 & 0.5591 & 0.5289 & 0.1828 & 0.1746 & 0.1586 \\
        \bottomrule
    \end{tabular}
\end{table}

\begin{table}[H]
    \centering
    \caption{Zero-shot cooperative hit rate $R_{300}$ as catalog size $F$ varies.}
    \label{tab:generalization_f}
    \begin{tabular}{cccccc}
        \toprule
        Catalog size ($F$) & OAPC & SW-Pop & LRU & LFU & FIFO \\
        \midrule
        600  & 0.5845 & 0.5478 & 0.1493 & 0.1356 & 0.1041 \\
        800  & 0.5734 & 0.5381 & 0.2028 & 0.1904 & 0.1433 \\
        1000 & 0.5630 & 0.5272 & 0.2187 & 0.2132 & 0.1845 \\
        1200 & 0.5565 & 0.5218 & 0.1940 & 0.1917 & 0.1309 \\
        1400 & 0.5568 & 0.5233 & 0.2059 & 0.2071 & 0.1622 \\
        \bottomrule
    \end{tabular}
\end{table}

\begin{table}[H]
    \centering
    \caption{Zero-shot cooperative hit rate $R_{300}$ as cache capacity $C$ varies.}
    \label{tab:generalization_c}
    \resizebox{\columnwidth}{!}{%
    \begin{tabular}{cccccc}
        \toprule
        Cache capacity ($C$) & OAPC & SW-Pop & LRU & LFU & FIFO \\
        \midrule
        10 & 0.4670 & 0.4381 & 0.1960 & 0.1698 & 0.1339 \\
        15 & 0.5223 & 0.4921 & 0.2110 & 0.1958 & 0.1615 \\
        20 & 0.5630 & 0.5272 & 0.2187 & 0.2132 & 0.1845 \\
        25 & 0.5920 & 0.5541 & 0.2278 & 0.2280 & 0.2065 \\
        30 & 0.6141 & 0.5752 & 0.2405 & 0.2440 & 0.2305 \\
        \bottomrule
    \end{tabular}%
    }
\end{table}

\begin{table}[H]
    \centering
    \caption{Zero-shot cooperative hit rate $R_{300}$ as Zipf exponent $\alpha$ varies.}
    \label{tab:generalization_alpha}
    \begin{tabular}{cccccc}
        \toprule
        Zipf exponent ($\alpha$) & OAPC & SW-Pop & LRU & LFU & FIFO \\
        \midrule
        0.8 & 0.2466 & 0.2064 & 0.0792 & 0.0708 & 0.0698 \\
        1.0 & 0.3978 & 0.3567 & 0.1283 & 0.1205 & 0.1149 \\
        1.2 & 0.5630 & 0.5272 & 0.2187 & 0.2132 & 0.1845 \\
        1.4 & 0.7093 & 0.6783 & 0.4079 & 0.4174 & 0.2972 \\
        1.6 & 0.8132 & 0.7894 & 0.6157 & 0.6409 & 0.5067 \\
        \bottomrule
    \end{tabular}
\end{table}

\section{Ablation Checkpoint Results}\label{app:ablation}

Table~\ref{tab:ablation_results} reports the absolute prefix-average cooperative hit rate at each checkpoint. For each variant, values are averaged over the same three frozen evaluation realizations. The difference curves in the main text are obtained by subtracting the OAPC-Full values from the corresponding variant values at each decision slot.

\begin{table}[H]
    \centering
    \caption{Component ablations on Scale1: prefix-average cooperative hit rates $R_t$ after 50, 100, 200, and 300 decisions, averaged over three test realizations. Higher is better. These absolute values complement the difference curves in Fig.~5.}
    \label{tab:ablation_results}
    \begin{tabular}{lcccc}
        \toprule
        Variant & $R_{50}$ & $R_{100}$ & $R_{200}$ & $R_{300}$ \\
        \midrule
        OAPC-Full          & 0.5250 & 0.5475 & 0.5583 & 0.5630 \\
        w/o Communication  & 0.5066 & 0.5284 & 0.5384 & 0.5420 \\
        w/o History        & 0.4686 & 0.4950 & 0.5075 & 0.5126 \\
        Independent Eviction & 0.5202 & 0.5427 & 0.5540 & 0.5587 \\
        \bottomrule
    \end{tabular}
\end{table}

\section{Training Pseudocode}\label{app:training_algorithm}

Algorithm~2 summarizes the multi-rollout policy-gradient update described in Section~$\mathrm{IV}$. It invokes Algorithm~1 in sampling mode. All rollouts for an instance share its coverage relation, initial caches, and request trajectory.
Their sampled actions yield different cache trajectories.

\begin{algorithm}[H]
\setcounter{algorithm}{1}
\caption{One OAPC Training Iteration}
\label{alg:oapc_training}
\begin{algorithmic}[1]
\Require A batch of $N$ training instances;
         $M\geq 2$ rollouts per instance;
         current parameters $\theta$
\Ensure Updated policy parameters $\theta$

\State $\triangleright$ \textbf{Step 1: Rollout Collection}
\For{$n=1,\ldots,N$}
    \For{$m=1,\ldots,M$}
        \State Sample a trajectory using
               Algorithm~1 in sampling mode
        \State Record the joint action log-probabilities
               $\log p_\theta(\mathbf a_{nmt}\mid\mathcal I_{nmt})$
        \State Evaluate the cooperative return
               $R_{nm}=T^{-1}\sum_{t=0}^{T-1}r_{nmt}$
    \EndFor
\EndFor

\State $\triangleright$ \textbf{Step 2: Advantage and Loss Computation}
\State Compute the instance-wise advantages
       $\widehat A_{nm}$ using~(23)
\State Form $\mathcal L(\theta)$ using the trajectory
       log-probabilities and detached advantages in~(24)

\State $\triangleright$ \textbf{Step 3: Parameter Update}
\State Compute $\nabla_\theta\mathcal L(\theta)$ and update $\theta$ 
\State \Return $\theta$
\end{algorithmic}
\end{algorithm}

\section{Coverage and Overlap Statistics}\label{app:coverage}

Table~\ref{tab:coverage_statistics} reports the multiple-coverage fraction for each benchmark scenario. S1--S5 have limited coverage overlap, whereas approximately 79--80\% of users in Scale1--Scale3 are covered by multiple agents.

\begin{table}[H]
\centering
\caption{Multiple coverage across benchmark scenarios, calculated as the number of users covered by at least two agents divided by the total number of users, multiplied by 100\%.}
\label{tab:coverage_statistics}
\begin{tabular}{lc}
\toprule
Scenario & Multiple coverage (\%) \\
\midrule
S1 & 0.0 \\
S2 & 2.5 \\
S3 & 5.0 \\
S4 & 3.0 \\
S5 & 3.0 \\
\midrule
Scale1 & 78.5 \\
Scale2 & 80.0 \\
Scale3 & 78.5 \\
\bottomrule
\end{tabular}
\end{table}

\section{Computational Costs and Unavailable Results}\label{app:na_reasons}

The experimental platform provides four NVIDIA RTX 4090 GPUs. Table~\ref{tab:na_reasons} summarizes the reasons for unavailable large-scale results. N/A denotes an unavailable evaluation, not a zero hit rate.

\begin{table}[H]
    \centering
    \caption{Reasons for unavailable large-scale results.}
    \label{tab:na_reasons}
    \small
    \setlength{\tabcolsep}{3pt}
    \begin{tabularx}{\columnwidth}{@{}ll>{\raggedright\arraybackslash}X@{}}
        \toprule
        Method & Scenarios & Reason \\
        \midrule
        OFTRL           & Scale1--Scale3 & Prohibitive runtime cost (48 h) \\
        IPPO            & Scale3         & GPU memory exhaustion \\
        Discrete MADDPG & Scale2--Scale3         & GPU memory exhaustion \\
        SFT LLM         & Scale1--Scale3 & Context-window limit \\
        GRPO LLM        & Scale1--Scale3 & Context-window limit \\
        \bottomrule
    \end{tabularx}
\end{table}

\end{document}